\documentclass[conference]{IEEEtran}
\IEEEoverridecommandlockouts

\usepackage{cite}
\usepackage{amsmath,amssymb,amsfonts}
\usepackage{graphicx}
\usepackage{textcomp}
\usepackage{xcolor}
\usepackage{booktabs}
\usepackage{array}
\usepackage{pgfplots}
\pgfplotsset{compat=1.16}

\def\BibTeX{{\rm B\kern-.05em{\sc i\kern-.025em b}\kern-.08em
    T\kern-.1667em\lower.7ex\hbox{E}\kern-.125emX}}

\begin{document}

\title{MLP-TAGE Hybrid: Why Larger Tables Beat a Learned Refinement of TAGE-SC-L}

\author{\IEEEauthorblockN{Shafayat Mowla Anik and Byeong Kil Lee}
\IEEEauthorblockA{\textit{Department of Electrical and Computer Engineering,} \\
\textit{University of Colorado, Colorado Springs, USA}\\
\{sanik, blee\}@uccs.edu}
}

\maketitle

\begin{abstract}
Branch predictors such as TAGE-SC-L are already very accurate, so it is unclear whether a neural model can still add useful information at a hardware cost that is worth paying. We study an MLP-TAGE hybrid in which a small multilayer perceptron (MLP), trained online, refines the medium- and low-confidence predictions of TAGE-SC-L using TAGE's internal signals, a 128-bit global history and a 16-bit per-branch history. We describe four successive implementations and the changes that made the MLP useful: better weight initialization, a wider set of branches it may override, a per-branch gating counter, a cross-entropy loss, and longer histories. On 98 CBP-5 traces that were not used for design, the final design lowers mean MPKI by 0.89\% (95\% confidence interval 0.48\% to 1.41\%), by 5.2\% on long server traces and by 0.6\% to 1.0\% on the other three workload classes. Most of the gain comes from low-confidence branches. Studies of initialization, width, depth, activation function and weight sharing, run on training traces, show that wider layers and Xavier initialization help, that one MLP shared by all branches keeps almost none of the gain, and that a linear model on the same inputs keeps 55\% of it (0.49\% on the held-out traces) at about a third of the extra storage. However, the design needs about 13 times the baseline's storage, and a TAGE-SC-L with enlarged tagged tables of the same size lowers mean MPKI by 9.6\%, about ten times as much. At equal storage the MLP refinement is therefore not competitive. We report it as a negative result, and show where a learned refinement can help and why it does not pay off against simply enlarging TAGE-SC-L.
\end{abstract}

\begin{IEEEkeywords}
Branch prediction, TAGE, machine learning, multilayer perceptron, processor architecture.
\end{IEEEkeywords}

\section{Introduction}
Modern processors keep dozens of instructions in flight, and a conditional branch whose direction is not known at fetch time forces the front end to guess. A wrong guess discards all the work done on the wrong path and costs a pipeline refill of 15 to 20 cycles or more, so branch prediction accuracy has a direct effect on performance and on energy. Because wider and deeper pipelines make each misprediction more expensive, even a small reduction in the misprediction rate matters, and branch prediction has remained an active research area for more than three decades.

The history of the field is a steady increase in the amount of branch history that predictors can use. Early two-level and hybrid predictors~\cite{yeh1991,mcfarling1993} indexed small tables of counters with short histories. Perceptron predictors~\cite{jimenez2001,jimenez2002} replaced the tables with a linear function of a long history, and path-based and piecewise-linear variants~\cite{jimenez2003,jimenez2005} and the Multiperspective Perceptron predictor~\cite{jimenez2016} refined this idea. Perceptron-based prediction has also been used in commercial cores, such as the Samsung Exynos family~\cite{grayson2020}. The TAGE family~\cite{seznec2006,seznec2011} then combined tagged tables indexed with geometrically increasing history lengths, and with a statistical corrector and a loop predictor it became TAGE-SC-L~\cite{seznec2014,seznec2016}, the winner of recent branch prediction championships and the usual reference design. More recently, attention has turned to the branches that such predictors still miss. A measurement study found that a small set of hard-to-predict branches accounts for a large share of the remaining mispredictions of state-of-the-art predictors~\cite{lin2019}, and convolutional neural networks trained offline on traces of the target program have been proposed to predict them~\cite{tarsa2019,zangeneh2020}. Other recent work attacks the same problem in different ways. Sparse per-branch models exploit the observation that many branches correlate with only a few positions in a long history~\cite{zouzias2022}. Whisper uses profiling to find hard branches in data-center applications and replaces their prediction by learned Boolean functions of the history~\cite{khan2022}. The Last-Level Branch Predictor adds a large second level of pattern storage behind TAGE, organized by program context, because a 64\,KB TAGE-SC-L still loses a large share of cycles to mispredictions on server workloads~\cite{schall2024}. The Bullseye predictor, a recent championship entry, flags hard-to-predict branches and hands them to branch-specific perceptrons next to a TAGE-SC-L~\cite{behrendt2025}. A survey of these techniques is given in~\cite{mittal2019}.

These approaches leave an open question. Offline-trained models need a training run for each program and a separate inference unit, and a perceptron on its own computes only a linear function of the history. TAGE-SC-L, on the other hand, already estimates how reliable each of its own predictions is~\cite{seznec2011conf}, and we measured that about half or more of its mispredictions occur at medium- or low-confidence predictions (Section~\ref{sec:diag}). A natural idea is therefore to let a small neural network, trained online while the program runs, take over only where TAGE-SC-L is unsure, using TAGE-SC-L's own internal signals together with longer global and per-branch local histories as inputs. Such a network adds nonlinear combinations of the history that table lookup does not provide, adapts to program phases without offline training, and leaves the high-confidence majority of branches to the predictor that already handles them well.

This work builds and evaluates that idea, which we call the MLP-TAGE hybrid. A multilayer perceptron (MLP) refines the medium- and low-confidence predictions of TAGE-SC-L, and a small table of counters decides whether its prediction may replace TAGE-SC-L's. Because the benefit of such a component has to be judged against its hardware cost, we do not only measure accuracy: we also account for the storage the MLP needs and compare the result with a TAGE-SC-L that spends the same storage on larger tables.

The paper makes six contributions. (1)~It describes successive MLP-TAGE designs and explains why the first failed. (2)~It identifies and fixes three defects of the second design: symmetric weight initialization, a very narrow override window, and a squared-error loss. (3)~It shows why the refined design helps only some workloads: the MLP is more accurate than TAGE-SC-L when they disagree only on long server traces. (4)~It shows that a 128-bit global history and a 16-bit local history make the MLP more accurate on all four workload classes, and evaluates the result on 98 distinct CBP-5 traces. (5)~It breaks the gain down by confidence class and tests the design choices: initialization, hidden size, depth, activation, one MLP per PC against shared and hashed MLPs, and a linear model on the same inputs. (6)~It compares the final design with a TAGE-SC-L of equal storage and finds the larger baseline far better, so the MLP refinement does not pay for its storage. Exploratory tests of a cheaper hashed-weight corrector reach the same conclusion.

The rest of the paper is organized as follows. Section~II covers background and related work, Section~III the proposed architecture, and Section~IV the methodology. Section~V presents the implementations, results, storage accounting and limitations, and Sections~VI and~VII give future directions and the conclusion.

\section{Background}

\subsection{Importance of Branch Prediction}
Branch prediction reduces pipeline stalls, increases instruction-level parallelism, and improves overall CPU efficiency. Static and dynamic predictors, such as local, global, and hybrid predictors, form the foundation of traditional techniques~\cite{yeh1991,mcfarling1993}. The TAGE family of predictors~\cite{seznec2006,seznec2011}, which combines tagged tables indexed with geometrically increasing history lengths, is the basis of the winning entries of recent branch prediction championships.

\subsection{Challenges with Traditional Predictors}
Traditional methods face four main limitations. \textit{Limited history length:} gshare and two-level predictors use short histories for feasibility, and so miss long-distance correlations~\cite{yeh1991}. \textit{Aliasing:} several branches map to the same table entry and update it in conflicting ways, which hashed indexing and partial tags reduce at the cost of complexity~\cite{michaud1997,seznec2014}. \textit{Complex patterns:} table-based predictors and perceptrons do not capture non-linear dependencies between branches~\cite{michaud1997}. \textit{Scalability and power:} larger tables and longer histories improve accuracy but raise power and limit scaling~\cite{jimenez2003}.

\subsection{Deep Learning in Branch Prediction}
Neural models can capture non-linear relationships, adapt to program phases in real time, and use history vectors, program counters and branch distances as inputs. Their drawbacks are computational overhead, since training and inference are costly in real time~\cite{jimenez2003}; hardware complexity and power; and overfitting to the workloads they were trained on.

\subsection{Related Work}
Neural branch prediction began with the perceptron predictor of Jim\'enez and Lin~\cite{jimenez2001,jimenez2002}, which learns a linear function of the global history. Later designs improved on it with path-based indexing~\cite{jimenez2003}, piecewise-linear functions~\cite{jimenez2005}, and combinations of many feature types, as in the Multiperspective Perceptron predictor~\cite{jimenez2016} that we use as a comparison point. Calder et al.\ had earlier applied neural networks to static branch prediction~\cite{calder1997}. In parallel, the TAGE predictor~\cite{seznec2006,seznec2011} and its statistical-corrector and loop-predictor extensions~\cite{seznec2014,seznec2016} became the dominant non-neural design, and Seznec showed that TAGE itself yields a storage-free confidence estimate~\cite{seznec2011conf}, which we use to decide where the MLP may act. More recently, convolutional neural networks trained offline have been proposed for the hardest branches~\cite{tarsa2019,zangeneh2020}. Closest in spirit to our findings is the work of Zouzias et al.~\cite{zouzias2022}, who observe that many branches correlate with only a few positions in a long history and build sparse linear models per branch with Lasso logistic regression. Their models are trained offline, stored in an auxiliary unit of at most 13 branches (2\,KB), and used next to an 8\,KB TAGE-SC-L, where they report a 2.3\% average MPKI reduction on 392 traces. They train offline on traces of the program that is then evaluated, whereas our MLP learns online and we evaluate on traces not used for design choices, and they target a small baseline and report no significant effect on the 64\,KB TAGE-SC-L that we use. Like them, we find that long history is what makes a learned component useful, but we find the MLP's gain spread over thousands of static branches on long server traces (Section~\ref{sec:storage}). Our approach keeps a strong table-based predictor, trains a small MLP online, and uses TAGE's own internal signals as inputs. Two recent designs are closer still. The Bullseye predictor~\cite{behrendt2025} adds a 28\,KB subsystem to a 159\,KB TAGE-SC-L: it identifies hard-to-predict branches, runs a trial phase in which TAGE-SC-L and two perceptrons (indexed by hashed local history or folded global history) predict in parallel, and then lets the perceptron take over the branches where it is more accurate. It is therefore also an online learned component working beside TAGE-SC-L, but it selects whole branches, whereas our MLP can override single predictions and is gated by the confidence TAGE-SC-L already computes. The Last-Level Branch Predictor~\cite{schall2024} is not a learned model, but its motivation supports our storage conclusion: its authors find that a 64\,KB TAGE-SC-L has an average MPKI of 2.91 on server workloads and that infinite storage would cut mispredictions by up to 36\%, and they respond by adding capacity. Surveys of these techniques are available in~\cite{mittal2019}.

Table~\ref{tab:related} summarizes how these approaches differ from ours in the aspects that matter for the comparison: how the model is trained, and the role it plays next to a table-based predictor.

\begin{table}[t]
\caption{Learned Branch Predictors and How This Work Differs}
\label{tab:related}
\centering
\scriptsize
\setlength{\tabcolsep}{2.5pt}
\begin{tabular}{p{1.9cm}p{1.6cm}p{1.1cm}p{2.7cm}}
\toprule
Approach & Model & Training & Role \\
\midrule
Perceptron~\cite{jimenez2001} & Linear, history & Online & Stand-alone predictor \\
Multiperspective perceptron~\cite{jimenez2016} & Linear, many feature types & Online & Stand-alone predictor \\
CNN helpers~\cite{tarsa2019,zangeneh2020} & Convolutional & Offline & Hard-to-predict branches, next to a baseline predictor \\
Sparse correlations~\cite{zouzias2022} & Lasso logistic regression & Offline & Small unit for at most 13 branches next to an 8\,KB TAGE-SC-L \\
Whisper~\cite{khan2022} & Boolean functions of history & Offline (profile) & Hard branches in data-center applications \\
Bullseye~\cite{behrendt2025} & Two perceptrons & Online & Hard-to-predict PCs, next to a 159\,KB TAGE-SC-L \\
TAGE-SC-L~\cite{seznec2016} & Counter sums & Online & Statistical corrector inside the predictor \\
This work & MLP (8 hidden) & Online & Overrides medium- and low-confidence TAGE-SC-L predictions \\
\bottomrule
\end{tabular}
\end{table}

\section{Proposed Solution: MLP-TAGE Hybrid}
This section describes the final MLP-TAGE hybrid. Section~V traces how the design was reached through four implementations and evaluates each of them.

\subsection{Motivation}
Predictors such as TAGE match histories against tables and capture subtle, non-linear patterns poorly, and they adapt slowly to changing program phases. MLPs learn non-linear relationships and adapt online. We therefore propose a hybrid in which TAGE-SC-L provides the baseline prediction and an MLP refines it, particularly for low-confidence branches, and we ask whether the strengths of both can be combined and what that costs in storage.

\subsection{Design Principles}
Four principles guided the design. \textit{Refine, do not replace:} the MLP can change a prediction only on branches that TAGE-SC-L classifies as medium or low confidence, so branches it already predicts well are never touched. \textit{Reuse what the predictor already knows:} the confidence class, the statistical-corrector score and the provider and alternate table indices are free to read, so they trigger the MLP and serve as part of its input. \textit{Learn online, branch by branch:} the MLP is trained after every branch with no offline run, each static branch has its own small network, and a new branch starts from an average of the networks already trained and not from scratch. \textit{Override only when the MLP has earned it:} a table of counters tracks whether the MLP or the base prediction was right when they disagreed, and an override is allowed only when the MLP has not been losing. The value of the result is then judged against its storage, by comparing with a TAGE-SC-L of the same total size (Section~\ref{sec:iso}).

\subsection{Architecture and Integration with TAGE-SC-L}
\begin{figure*}[t]
\centering
\includegraphics[width=\textwidth]{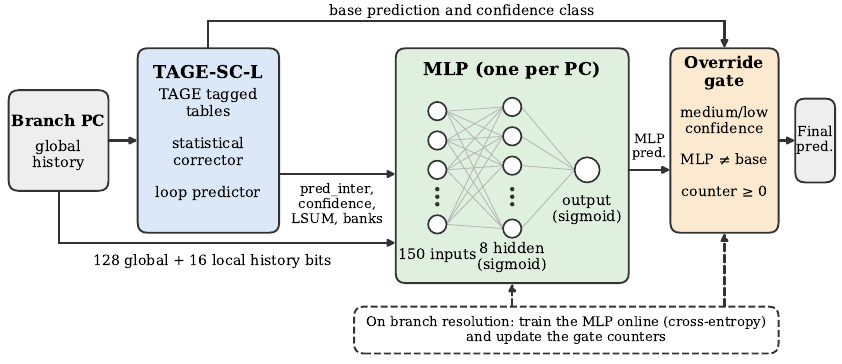}
\caption{Architecture of the MLP-TAGE hybrid. TAGE-SC-L supplies the base prediction, its confidence class, and the internal signals used as MLP features. The override gate selects between the base and MLP predictions.}
\label{fig:arch}
\end{figure*}

Fig.~\ref{fig:arch} shows the organization. The MLP is attached after TAGE-SC-L's final selection and does not change how TAGE-SC-L computes its prediction. TAGE-SC-L combines a bimodal base predictor, several tagged tables indexed with geometrically increasing history lengths, a statistical corrector (SC), and a loop predictor, and it chooses among them to form its base prediction. It also classifies the prediction as high, medium or low confidence from the counter of its provider table~\cite{seznec2011conf}. For each conditional branch the hybrid works as follows.

\textit{Prediction.} (1)~TAGE-SC-L produces its base prediction and confidence class as usual. (2)~The 150-element input vector is built from TAGE-SC-L's signals and the global and local histories (Section~\ref{sec:inputs}), and the MLP of this PC is looked up, or created if the PC is new. (3)~The MLP computes its output; above 0.5 means taken. (4)~If the confidence class is medium or low and the MLP disagrees with the base prediction, the branch is a candidate for an override. The gate looks up a counter indexed by a hash of the PC, and if it is not negative the MLP's prediction becomes the final prediction (Section~\ref{sec:gate}).

\textit{Update, after the branch resolves.} (1)~TAGE-SC-L updates its tables as usual. Its update logic sees the final prediction, as in the original code, so an override can change which entries it allocates. The hybrid is therefore not a pure overlay, and all comparisons are made against a TAGE-SC-L run of its own. (2)~For a candidate branch, the gate counter is incremented when the MLP was right and decremented when the base prediction was right. (3)~The MLP of this PC takes one gradient step towards the outcome, using the inputs saved at prediction time. This happens on every branch, not only on candidates. (4)~The shared weight average and the branch's local history are updated.

\subsection{MLP Inputs}
\label{sec:inputs}
The network has 150 inputs in three groups (Table~\ref{tab:inputs}). The first group holds six signals from TAGE-SC-L: \texttt{pred\_inter}, the intermediate TAGE prediction before the statistical corrector; \texttt{HighConf}, whether the prediction is high confidence; the PC divided by the largest PC seen so far; \texttt{LSUM}, the statistical-corrector sum, divided by half its threshold; and \texttt{HitBank} and \texttt{AltBank}, the indices of the provider and alternate tables, divided by the number of tables. The last two indicate how long a history TAGE found a match for. The second group is the 128 most recent global branch outcomes, and the third is the 16 most recent outcomes of the branch itself, kept per PC. Outcomes are encoded as $+1$ for taken and $-1$ for not taken.

\begin{table}[t]
\caption{Input Vector of the Final MLP}
\label{tab:inputs}
\centering
\footnotesize
\begin{tabular}{lcl}
\toprule
Group & Inputs & Encoding \\
\midrule
TAGE-SC-L signals & 6 & scalars, normalized \\
Global history & 128 & $\pm1$ per outcome \\
Local history & 16 & $\pm1$ per outcome \\
\midrule
Total & 150 & \\
\bottomrule
\end{tabular}
\end{table}

The global history gives the MLP direct access to correlations that TAGE-SC-L sees only through folded and hashed indices, and the local history gives it the recent behavior of the branch itself. Section~\ref{sec:hist} shows that these two groups, especially the long global history, account for most of the improvement, whereas extra detail from the TAGE provider added almost nothing.

\subsection{Network and Online Learning}
\label{sec:network}
The MLP is fully connected, with 150 inputs, one hidden layer of 8 neurons with sigmoid activation, and one sigmoid output neuron. Its training follows these rules.
\begin{itemize}
\item \textit{Loss and update.} After each branch resolves, one step of back-propagation~\cite{rumelhart1986} is taken with a cross-entropy loss, so the output error is the target (1 for taken, 0 for not taken) minus the output, and a learning rate of 0.2 chosen on training traces. Weights and biases are floating point in the simulator.
\item \textit{One MLP per static branch.} Each PC has its own weights, which lets the network specialize. The simulations keep an unbounded table of such MLPs, and Sections~\ref{sec:abl} and~\ref{sec:storage} study what happens when the table is bounded or shared.
\item \textit{Initialization.} The weights of the first MLP are drawn uniformly from $[-0.5,0.5)$ to break the symmetry between the hidden neurons (Section~\ref{sec:abl} compares other ranges). Every later MLP starts as a copy of a shared set of weights, which is an exponential moving average, with rate 0.5, of the weights of the MLPs trained so far and is updated after every training step. A new branch therefore starts from what the other branches have learned and not from random values.
\end{itemize}

\subsection{Override Rule and Gate}
\label{sec:gate}
The MLP may override only on branches whose confidence class is medium or low, and only when its prediction differs from the base prediction. For such a candidate branch, a table of 4096 four-bit saturating counters, indexed by a hash of the PC, decides whether to accept the override. A counter ranges from $-8$ to $7$ and starts at 0. It counts up when the MLP was right in a disagreement and down when the base prediction was right. The MLP's prediction is used when the counter is zero or higher. Branches whose PCs hash to the same entry share a counter, which keeps the table small. Stronger gates changed the mean MPKI by at most 0.17 points (Section~\ref{sec:hist}), so we keep this simple one.

\subsection{Hardware Cost and Feasibility}
\label{sec:hw}
This subsection counts the work the design implies. Latency, power and fixed-point accuracy were not measured; the points below follow from the structure of the design and show what a hardware evaluation would have to examine.

\textit{Operations.} For each conditional branch the forward pass performs about 1{,}200 multiply-accumulate operations (150 inputs by 8 hidden neurons) plus 8 for the output neuron and 9 sigmoid evaluations. The 144 history inputs are $\pm1$, so for them each multiplication is an addition or subtraction, and only the six TAGE-SC-L signals need real multiplications. Training adds a backward pass of about the same size, 1{,}208 weight updates per branch, because the MLP trains on every branch and not only on candidates.

\textit{Latency.} The MLP needs TAGE-SC-L's confidence class, \texttt{LSUM} and bank indices, so it cannot start before TAGE-SC-L has produced them. Its latency is added to TAGE-SC-L's unless the MLP's prediction is delivered late, as an overriding predictor, which is only useful if the front end can tolerate a redirect when the MLP changes the prediction. Because it acts only on medium- and low-confidence branches, such redirects would be limited to those branches. Our experiments do not model this, and the IPC effect of the extra latency is therefore unknown.

\textit{Weight access and update.} Each prediction reads 1{,}208 weights of one MLP, and each update reads and writes them again. Storing them in one wide memory row and updating the eight hidden neurons in parallel is plausible, but an update every branch is a heavier requirement than the single counter increments of TAGE-SC-L. The weights are 32-bit floating point in the simulator and are costed at 8 bits in the storage accounting, and we did not test whether 8-bit fixed-point weights keep the accuracy.

\textit{Storage.} The accounting in Section~\ref{sec:storage} charges 12{,}136 bits per MLP and about 12.9 times the baseline for 512 MLPs, local histories and the gate. It assumes a bounded table, whereas most simulations use an unbounded one; Section~\ref{sec:abl} measures the effect.

\section{Evaluation Methodology}
We evaluated the proposed MLP-TAGE Hybrid using the simulator of the Championship Branch Prediction (CBP-5, 2016) framework~\cite{cbp5}, a widely used infrastructure that provides standardized tools and benchmarks for evaluating branch predictors.

\subsection{Workloads}
The evaluation used CBP-5 traces from four workload classes: long server, short server, long mobile and short mobile applications. They cover a range of branch patterns, including hard-to-predict branches and changing behavior.

Two trace sets were used. The first is a set of eight traces (seven distinct; SHORT\_MOBILE-4 is a byte-identical copy of LONG\_MOBILE-1 and is therefore counted twice in the averages), used for the original comparison against the other predictors (Fig.~\ref{fig:second}). The second is a larger set of 98 distinct traces from the CBP-5 evaluation suite: 5 long server, 29 short server, 14 long mobile, and 50 short mobile. Traces whose contents duplicate a trace in the training suite were excluded, and design parameters, including the learning rate and the history lengths, were selected on training traces only.

\subsection{Metric}
The primary metric is Mispredictions Per Kilo Instructions (MPKI), the number of mispredicted branches per 1{,}000 instructions. Lower is better.

\subsection{Simulation Setup}
The CBP-5 simulator was configured to evaluate TAGE-SC-L (the baseline), the Multiperspective Perceptron Predictor, Dynamically Reconfigurable TAGE (an advanced hybrid from CBP-5), and the proposed MLP-TAGE Hybrid. For the larger trace set, only TAGE-SC-L and variants of the MLP-TAGE Hybrid were simulated.

\section{Implementation and Results}

\begin{figure*}[!t]
\centering
\includegraphics[width=\textwidth]{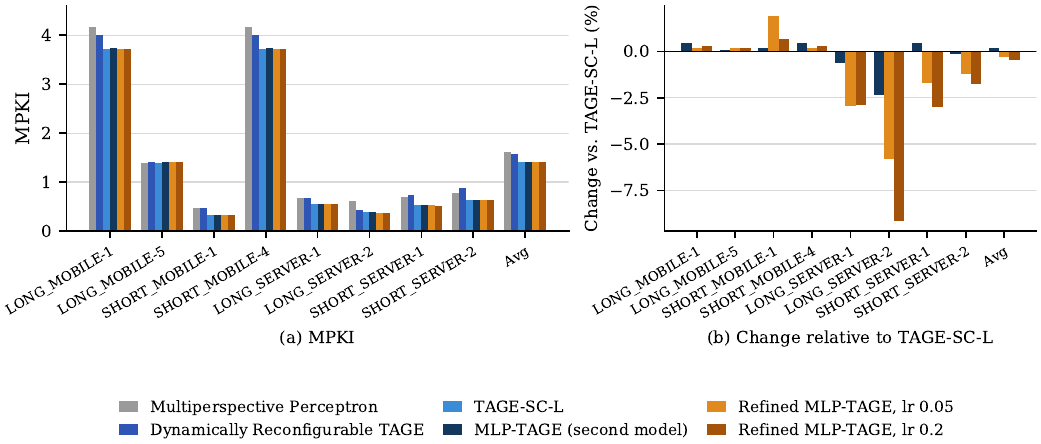}
\caption{Comparison on the eight-trace set. (a)~MPKI of the Multiperspective Perceptron, Dynamically Reconfigurable TAGE, TAGE-SC-L, the second MLP-TAGE model, and the refined MLP-TAGE at learning rates 0.05 and 0.2. (b)~Change in MPKI of the three MLP-TAGE variants relative to TAGE-SC-L (negative is better). SHORT\_MOBILE-4 is a copy of LONG\_MOBILE-1. LONG\_SERVER-2 and SHORT\_MOBILE-1 also appear in the training set.}
\label{fig:second}
\end{figure*}

\subsection{First Implementation}

\subsubsection{Input Features}
The first implementation used three groups of input features: (i)~a 24-bit branch history vector holding the outcomes of the previous branches (1 for taken, 0 for not taken); (ii)~the program counter (PC), normalized by the maximum observed PC; and (iii)~the branch target distance (BTD), i.e., the distance between the branch target and the PC, normalized for scaling.

\subsubsection{Architecture}
The network has an input layer of 26 neurons (24 history bits, the normalized PC, and the normalized BTD), a hidden layer of 8 neurons with ReLU activation, and a single output neuron with sigmoid activation for binary (taken/not-taken) classification.

\subsubsection{Outcome}
The first implementation failed because its features did not capture enough information about branch behavior: the normalized PC and BTD correlate too weakly with the outcome. On four traces its MPKI was 10.84 (LONG\_MOBILE-1), 1.26 (SHORT\_MOBILE-1), 3.90 (LONG\_SERVER-1) and 4.59 (SHORT\_SERVER-1), against 3.72, 0.32, 0.56 and 0.53 for TAGE-SC-L, that is, 2.9 to 8.6 times higher.

\subsection{Second Implementation}
Learning from these limitations, the second implementation incorporated features derived from TAGE intermediate predictions, which improved both accuracy and adaptability.

\subsubsection{Features, Architecture and Integration}
The inputs are \texttt{pred\_inter}, the intermediate TAGE prediction; the normalized PC; \texttt{LSUM}, the normalized statistical corrector score; and \texttt{HitBank} and \texttt{AltBank}, which indicate the history lengths of the TAGE hits. They feed a fully connected hidden layer of 8 sigmoid neurons and a single sigmoid output neuron, trained online after every branch by back-propagation~\cite{rumelhart1986} with a squared-error loss. The MLP refines TAGE's predictions, particularly for low-confidence branches. Global weights shared across all PCs provide generalized learning, and local weights unique to each PC fine-tune the predictions for specific branches.

\subsection{Results of the First and Second Implementations}

Fig.~\ref{fig:second} shows the performance after integrating the TAGE intermediate predictions into the MLP. The second implementation outperformed the Multiperspective Perceptron and Dynamically Reconfigurable TAGE predictors and came close to the state-of-the-art TAGE-SC-L predictor, although its average MPKI (1.4144) is slightly higher than that of TAGE-SC-L (1.4115).

The second implementation is slightly better than TAGE-SC-L on two traces (LONG\_SERVER, 0.5589 versus 0.5624 MPKI, and LONG\_SERVER-2, 0.3900 versus 0.3993) and slightly worse on the others. The failure of the first implementation shows the importance of feature selection, and giving the MLP the intermediate signals of a strong predictor is far more effective than raw history and address features. The second implementation did not, however, improve on the baseline overall, which motivated the analysis in the next subsection. Panel~(b) of Fig.~\ref{fig:second} also shows the refined design described there: on this set it lowers average MPKI by 0.31\% at a learning rate of 0.05 and by 0.47\% at 0.2, with the largest gains on LONG\_SERVER-2 ($-5.8\%$ and $-9.1\%$) and smaller gains on the other server traces. These eight-trace numbers are optimistic. LONG\_SERVER-2 and SHORT\_MOBILE-1 are also in the training set used to choose the learning rate, and one trace is counted twice, so Section~\ref{sec:eval98} gives the fairer result.

\subsection{Third Implementation: Refined MLP-TAGE}

\subsubsection{Diagnosis}
\label{sec:diag}
We instrumented the second implementation and found three defects. First, every weight was initialized to the same constant (0.01), so the eight hidden neurons received identical updates and never diverged, and the network behaved as a single neuron, equivalent to logistic regression. Second, the MLP could override TAGE only for low-confidence predictions on which TAGE and the statistical corrector disagreed. On SHORT\_MOBILE-1 this window held 761 events among about 11.9 million conditional branches, so the MLP had almost no influence. An analysis of where TAGE-SC-L mispredicts showed that 49\% to 76\% of its mispredictions occur at medium- or low-confidence predictions, so a much larger window exists. Third, the squared-error loss on a sigmoid output yields vanishing gradients exactly when the output is confidently wrong. We also corrected the backward pass, which updated the output-layer weights before computing the hidden-layer errors.

\subsubsection{Changes}
The refined design makes the following changes, which are described in full in Section~III. (i)~The first PC's weights are initialized uniformly at random in $[-0.5, 0.5)$, which breaks the symmetry (Section~\ref{sec:abl} compares this range with Xavier and He initialization), and weights for each later PC are initialized from an exponential moving average of the weights of earlier PCs (global weights). (ii)~The MLP may act on every branch that TAGE's confidence estimate~\cite{seznec2011conf} classifies as medium or low, not only on the narrow window. (iii)~A table of 4096 four-bit saturating counters, indexed by a hash of the PC, tracks whether the MLP or the base prediction was right when they disagreed; the MLP overrides TAGE only when the counter is non-negative. (iv)~The input vector now has 22 elements: the six TAGE-SC-L signals of Section~III plus the 16 most recent global history bits encoded as $\pm1$. (v)~The loss is cross-entropy, so the output error is simply the target minus the output. (vi)~The learning rate, previously 0.01, is a tunable parameter. The hidden layer still has 8 sigmoid neurons and the output is a single sigmoid neuron.

The resulting organization is the one described in Section~III and shown in Fig.~\ref{fig:arch}.

\subsubsection{Effect of Each Change}
Table~\ref{tab:ablation} adds the changes one at a time on the eight-trace set. Every change lowers average MPKI. Random initialization alone is slightly beneficial, widening the window and adding the gate help more, and history features with cross-entropy loss add another 0.08 percentage points. A learning rate of 0.05 gives the best result on this set. The rebuilt original design gives 1.4122 MPKI, slightly different from the 1.4144 of Fig.~\ref{fig:second}, which came from an earlier build.

\begin{table}[t]
\caption{Effect of Each Change on the Eight-Trace Set (Average MPKI)}
\label{tab:ablation}
\centering
\begin{tabular}{lcr}
\toprule
Configuration & MPKI & vs.\ TAGE-SC-L \\
\midrule
TAGE-SC-L & 1.4115 & -- \\
Original MLP-TAGE (rebuilt) & 1.4122 & $+0.05\%$ \\
\quad + random initialization & 1.4106 & $-0.07\%$ \\
\quad + wider window and gate & 1.4091 & $-0.17\%$ \\
\quad + history and cross-entropy & 1.4079 & $-0.25\%$ \\
\quad + learning rate 0.05 & 1.4072 & $-0.31\%$ \\
\bottomrule
\end{tabular}
\end{table}

\subsection{Results of the Third Implementation on 98 Traces}
\label{sec:eval98}
Table~\ref{tab:eval98} compares the refined (third) design with TAGE-SC-L on the 98-trace set. The table reports the change in mean MPKI per workload class for three learning rates, and the number of traces on which the MLP-TAGE hybrid wins or loses by more than 0.05\% (traces with a baseline below 0.01 MPKI are excluded from the counts, since their ratios are dominated by rounding).

\begin{table}[!t]
\caption{Change in Mean MPKI Versus TAGE-SC-L on 98 CBP-5 Traces (Negative Is Better)}
\label{tab:eval98}
\centering
\footnotesize
\setlength{\tabcolsep}{3pt}
\begin{tabular}{lrrrrrr}
\toprule
 & & TAGE-SC-L & \multicolumn{3}{c}{Change in mean MPKI} & W/L \\
\cmidrule(lr){4-6}
Class & $n$ & MPKI & lr 0.01 & lr 0.05 & lr 0.2 & (lr 0.2) \\
\midrule
Long server & 5 & 1.156 & $-1.13\%$ & $-2.80\%$ & $\mathbf{-3.59\%}$ & 5/0 \\
Short server & 29 & 3.425 & $-0.23\%$ & $-0.36\%$ & $-0.38\%$ & 19/7 \\
Long mobile & 14 & 1.446 & $-0.20\%$ & $-0.21\%$ & $-0.18\%$ & 5/5 \\
Short mobile & 50 & 2.142 & $+0.15\%$ & $-0.02\%$ & $+0.22\%$ & 8/19 \\
\midrule
All & 98 & 2.372 & $-0.08\%$ & $\mathbf{-0.25\%}$ & $-0.17\%$ & 37/31 \\
\bottomrule
\end{tabular}
\end{table}

For the third implementation the results divide cleanly by workload. All five long server traces improve at learning rates 0.05 and 0.2 (per-trace values in \texttt{data/eval98.csv}), by 1.0\% to 4.1\% at 0.05 and 1.4\% to 5.5\% at 0.2. The rate of 0.2 was chosen on training traces, where the long server gain grew with the learning rate and short server gains peaked near 0.2. Short server traces improve consistently but by little (about 0.4\%), and mobile traces do not improve, so a higher learning rate trades long-server gain against mobile loss. The largest percentage losses (up to $+50\%$) occur on traces whose baseline is about 0.001 MPKI and are not meaningful in absolute terms.

\subsection{Where the MLP Can Help, and Why It Differs by Workload}
\label{sec:why}
We first asked whether the MLP simply has less to work on in mobile traces. We instrumented the refined design (learning rate 0.2) on 13 held-out traces: all five long server traces, and two to three of each of the other classes, taking the highest-MPKI ones. The branches the MLP can act on (medium or low confidence) hold 36\% to 46\% of TAGE-SC-L's mispredictions in every class (Table~\ref{tab:why}), so the ceiling on the gain is about the same everywhere. What differs is accuracy: among the branches on which the MLP and TAGE-SC-L disagree, the MLP is right 52\% to 64\% of the time on long server traces but only 43\% to 49\% on the others. Below 50\% the MLP makes more things worse than better, and the gate, which only looks at each branch's past record, cannot repair that. A net gain therefore appears only on long server traces. This also revises our earlier guess that the split was caused by how mispredictions are spread across static branches.

\begin{table}[t]
\caption{Reach and Accuracy of the MLP on 13 Held-Out Traces (Refined Design, lr 0.2)}
\label{tab:why}
\centering
\footnotesize
\setlength{\tabcolsep}{3pt}
\begin{tabular}{lrccc}
\toprule
Class & Traces & Base mispredictions & MLP right when & Overrides \\
 & & in scope & it disagrees & that helped \\
\midrule
Long server & 5 & 38--44\% & 52--64\% & 61--69\% \\
Short server & 3 & 37--44\% & 49\% & 51\% \\
Long mobile & 2 & 36--44\% & 45--46\% & 47--52\% \\
Short mobile & 3 & 42--46\% & 43--46\% & 45--48\% \\
\bottomrule
\end{tabular}
\end{table}

We then tested whether the other classes simply need more training. Replaying a short server or short mobile trace four times did not raise the MLP's accuracy (SHORT\_SERVER-185: 49.3\% on the first pass, 50.0\% on the fourth; SHORT\_MOBILE-94: 43.4\% and 43.4\%), and accuracy does not rise with how often a branch has executed: the MLP is right only about 49\% of the time on branches that had already run more than 10,000 times. Within a long trace, accuracy rises only during the first 30 million branches (LONG\_SERVER-1: 53\% to 60\%) and then stays flat, while on LONG\_MOBILE-8 it is 46\% throughout. The limit is therefore the information in the MLP's inputs, not the amount of training, which led to the feature experiments below.

\subsection{Fourth Implementation: Longer Histories}
\label{sec:hist}
We added three kinds of input, and tried each on a set of 32 training traces (13 short mobile, 8 long mobile, 8 short server and 3 long server) at learning rate 0.2: (i)~detail from the TAGE provider (its counter value, \texttt{MedConf}, the provider and alternate predictions, and the alternate's confidence); (ii)~a longer global history of 32, 64 or 128 bits, in place of 16; and (iii)~the last 8 or 16 outcomes of the branch itself (local history), kept per PC. Table~\ref{tab:feat} shows the result. The TAGE-provider inputs add almost nothing. Longer global history gives the largest improvement: short server traces improve from $-2.8\%$ to $-9.5\%$ and the all-trace mean from $-0.9\%$ to $-3.1\%$ at 128 bits. Local history helps most on long server traces. The combination of a 128-bit global history and a 16-bit local history has the lowest mean (the selected design); 128 bits alone has fewer losing traces (7 against 11 of 32), so we report both on the held-out set. Stronger gates (a gate that starts closed, higher thresholds, and an additional global counter) changed the mean by at most 0.17 points, so the gate is unchanged.

\begin{table}[t]
\caption{Effect of Added Inputs on 32 Training Traces (Change in Mean MPKI Versus TAGE-SC-L, lr 0.2)}
\label{tab:feat}
\centering
\scriptsize
\setlength{\tabcolsep}{2pt}
\begin{tabular}{lccccc}
\toprule
Inputs & Long srv & Short srv & Long mob & Short mob & All \\
\midrule
16-bit global (third impl.) & $-5.1\%$ & $-2.8\%$ & $+0.1\%$ & $0.0\%$ & $-0.9\%$ \\
\quad + TAGE provider detail & $-5.2\%$ & $-3.4\%$ & $+0.2\%$ & $+0.2\%$ & $-1.0\%$ \\
64-bit global & $-6.0\%$ & $-7.3\%$ & $-0.1\%$ & $-0.3\%$ & $-2.3\%$ \\
128-bit global & $-6.5\%$ & $-9.5\%$ & $-0.4\%$ & $-0.4\%$ & $-3.1\%$ \\
16-bit local only & $-7.7\%$ & $-4.8\%$ & $0.0\%$ & $-0.3\%$ & $-1.7\%$ \\
128-bit global + 16-bit local & $-7.4\%$ & $-10.6\%$ & $-0.3\%$ & $-0.4\%$ & $\mathbf{-3.3\%}$ \\
\bottomrule
\end{tabular}
\end{table}

\begin{figure}[!tb]
\centering
\includegraphics[width=\columnwidth]{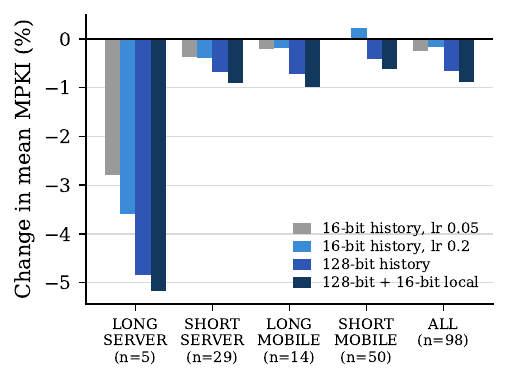}
\caption{Change in mean MPKI relative to TAGE-SC-L by workload class on 98 held-out traces, for the third implementation at two learning rates and for the longer-history designs (negative is better).}
\label{fig:third}
\end{figure}

Table~\ref{tab:final} and Fig.~\ref{fig:third} give the held-out result. Both new variants improve on the third implementation in every class. The selected design lowers the mean MPKI by 0.89\% over all 98 traces (the third implementation at its best learning rate gave 0.25\%), wins on 58 traces and loses on 18, and, unlike before, helps short mobile traces ($-0.62\%$, 21 wins and 11 losses) and long mobile traces ($-0.98\%$). The gains are smaller than on the training set (3.3\%), which is the expected size of the selection effect: the training numbers were used to choose the design, so they are optimistic, and the held-out figures are the ones to quote. The largest gain remains on long server traces ($-5.2\%$, all five improve).

\begin{table}[t]
\caption{Held-Out Result of the Longer-History Designs on 98 Traces (Change in Mean MPKI Versus TAGE-SC-L)}
\label{tab:final}
\centering
\footnotesize
\setlength{\tabcolsep}{3pt}
\begin{tabular}{lrcccr}
\toprule
Class & $n$ & 16-bit, lr 0.2 & 128-bit & 128 + local & W/L \\
\midrule
Long server & 5 & $-3.59\%$ & $-4.84\%$ & $\mathbf{-5.16\%}$ & 5/0 \\
Short server & 29 & $-0.38\%$ & $-0.67\%$ & $\mathbf{-0.91\%}$ & 25/4 \\
Long mobile & 14 & $-0.18\%$ & $-0.73\%$ & $\mathbf{-0.98\%}$ & 7/3 \\
Short mobile & 50 & $+0.22\%$ & $-0.42\%$ & $\mathbf{-0.62\%}$ & 21/11 \\
\midrule
All & 98 & $-0.17\%$ & $-0.67\%$ & $\mathbf{-0.89\%}$ & 58/18 \\
\bottomrule
\end{tabular}
\end{table}

Because the headline gain is small, we checked how much of it could be chance (script \texttt{scripts/stats\_eval98.py}). A bootstrap over the 98 traces (10,000 resamples of traces with replacement, percentile interval, applied to the ratio of the mean MPKIs) gives a 95\% confidence interval of $-1.41\%$ to $-0.48\%$ for the change in mean MPKI. The median per-trace change is $-0.32\%$, smaller than the mean because the mean is dominated by long server traces, and a paired Wilcoxon signed-rank test on the 85 traces with a nonzero difference gives $p=3\times10^{-6}$ (normal approximation, zero differences dropped; the same method is used for all $p$-values in this paper). By class, the interval excludes zero for short server ($-1.76\%$ to $-0.38\%$) and long server ($-6.65\%$ to $-3.55\%$), but not for long mobile ($-3.29\%$ to $+0.34\%$) or short mobile ($-1.44\%$ to $+0.02\%$). With five long server traces the smallest possible two-sided Wilcoxon $p$ is $0.0625$, so we do not claim significance there from the test alone, although all five improve. The traces are a fixed benchmark set and not a random sample of programs, so the intervals describe variation across this set and do not show that the gain generalizes. We did not measure the effect of random seeds; the only random numbers are the first branch's initial weights, since later MLPs start from an average of existing weights.

\subsection{Breakdown by Confidence Level}
\label{sec:conf}
The hybrid acts only on branches that TAGE-SC-L rates as medium or low confidence, so we measured what happens in each class on the 98 held-out traces. A branch is \emph{corrected} if the base prediction was wrong and the final one is right, and \emph{introduced} if the base prediction was right and the final one is wrong. Because TAGE trains on the final prediction, an override also changes TAGE's own state, so the baseline accuracy in the table comes from a separate run of plain TAGE-SC-L with the same counters. One trace, SHORT\_MOBILE-63, is left out: the MLP moves 5.1 million of its branches into the low-confidence class with no change in its MPKI (0.0054), and this trace would dominate the totals. The figures are totals over branches, so the large server traces carry the most weight.

\begin{table}[t]
\caption{Confidence-Level Breakdown on 97 Held-Out Traces (Branch Totals, in Millions)}
\label{tab:conf}
\centering
\scriptsize
\setlength{\tabcolsep}{1.5pt}
\begin{tabular}{llrrrrrr}
\toprule
 & & \multicolumn{2}{c}{Accuracy (\%)} & \multicolumn{3}{c}{Overrides (M)} & Right \\
\cmidrule(lr){3-4}\cmidrule(lr){5-7}
Design & Class & Plain & Hybrid & Corrected & Introduced & Net & (\%) \\
\midrule
Third & Medium & 78.73 & 78.57 & 0.710 & 0.752 & $-0.042$ & 48.6 \\
 & Low & 72.86 & 73.62 & 1.389 & 1.025 & $+0.364$ & 57.5 \\
Final & Medium & 78.73 & 79.14 & 1.561 & 1.261 & $+0.300$ & 55.3 \\
 & Low & 72.86 & 74.48 & 2.347 & 1.514 & $+0.833$ & 60.8 \\
\bottomrule
\end{tabular}
\end{table}

Table~\ref{tab:conf} (``Plain'' is TAGE-SC-L, ``Hybrid'' is MLP-TAGE, and ``Right'' is the share of overrides that corrected a misprediction) shows that almost all of the gain comes from the low-confidence class. In the final design the MLP corrects 2.35 million low-confidence mispredictions and introduces 1.51 million new ones, a net gain of 0.83 million, and raises accuracy in that class from 72.86\% to 74.48\%. In the medium-confidence class it corrects 1.56 million and introduces 1.26 million, so the net gain is 0.30 million and accuracy rises by only 0.4 points. In the third implementation the medium-confidence class is a net loss ($-0.04$ million), and the low-confidence class gains 0.36 million. Only 55\% to 61\% of the final design's overrides are right, so each correct override is paid for by almost one wrong one. High-confidence branches are not touched by the MLP, and their misprediction count changes by less than 0.1\% (36.68 million against 36.69 million).

The breakdown by workload class (data in \texttt{data/confidence\_breakdown.csv}) shows the same pattern as the MPKI results. For the final design the low-confidence class has its largest net gain on long server traces (accuracy 80.52\% to 83.22\%, 71\% of overrides right), a smaller one on short server traces (72.65\% to 74.23\%) and long mobile traces (70.92\% to 71.48\%), and 58.8\% of overrides right on short mobile traces. The net gain in the medium-confidence class is below 0.04 million on both server classes and long mobile. Over all 98 traces, the final design has a net gain in the low-confidence class on 73 traces and a net loss on 21, and in the medium-confidence class a gain on 45 and a loss on 44.

\subsection{Design-Choice Studies}
\label{sec:abl}
This subsection tests choices the designs above fixed without testing: the initial weights, the activation function, the hidden layer of eight neurons, and one MLP for every PC. Results are changes in mean MPKI relative to TAGE-SC-L on the training traces, with the 128-bit global and 16-bit local history, learning rate 0.2 and the gate unchanged. The initialization, size and activation tests omit the two largest training traces (SHORT\_SERVER-1 and LONG\_SERVER-1) to save simulation time, so they use 30 of the 32 traces, and the final design scores $-3.32\%$ on that subset. Differences of about 0.1 points are within noise, and these numbers are optimistic for the same selection reason as before.

\subsubsection{Initialization and Activation}
The range $[-0.5, 0.5)$ was chosen only because it breaks the symmetry between hidden neurons. Xavier/Glorot initialization draws uniformly from $\pm\sqrt{6/(n_\mathrm{in}+n_\mathrm{out})}$ and suits sigmoid and tanh units, and He/Kaiming initialization draws from a normal distribution with standard deviation $\sqrt{2/n_\mathrm{in}}$ and is designed for ReLU units. With 150 inputs and 8 hidden neurons, Xavier gives $\pm 0.195$ for the hidden layer and $\pm 0.816$ for the output layer, and He gives a standard deviation of 0.115, so our range is 2.6 times wider than Xavier's for the hidden layer. Only the first PC's weights are drawn at random, because every later PC starts from a moving average of earlier ones.

\begin{table}[t]
\caption{Initialization and Hidden Activation on 30 Training Traces (Change in Mean MPKI Versus TAGE-SC-L, \%)}
\label{tab:init}
\centering
\scriptsize
\setlength{\tabcolsep}{3pt}
\begin{tabular}{lrrrrrr}
\toprule
Variant & Sh. mob & Lg. mob & Sh. srv & Lg. srv & All & W/L \\
\midrule
Uniform $\pm0.5$, sigmoid & $-0.4$ & $-0.3$ & $-10.9$ & $-10.0$ & $-3.32$ & 12/11 \\
Xavier, sigmoid & $-0.6$ & $-0.3$ & $-11.8$ & $-11.4$ & $\mathbf{-3.60}$ & 16/3 \\
He, sigmoid & $-0.5$ & $-0.6$ & $-11.1$ & $-9.7$ & $-3.55$ & 13/4 \\
Uniform $\pm0.5$, tanh & $-0.3$ & $-0.3$ & $-5.5$ & $-8.4$ & $-1.89$ & 11/8 \\
Uniform $\pm0.5$, ReLU & $+0.1$ & $+0.2$ & $-1.8$ & $-6.3$ & $-0.55$ & 8/14 \\
\bottomrule
\end{tabular}
\end{table}

Table~\ref{tab:init} shows that both fan-based schemes are slightly better than our range: Xavier lowers the mean MPKI by 0.28 points more than the uniform range, and loses on 3 traces instead of 11. The difference in the mean is about the size of noise, but the better win-loss record is consistent across both schemes. On the 98 held-out traces, Xavier initialization lowers mean MPKI by 1.03\% against 0.89\%, with a larger gain in every workload class (long server $-6.26\%$ against $-5.16\%$). It does not change any conclusion, and we keep the uniform-range numbers as the headline result because the rest of the paper was measured with them. Sigmoid is clearly the best activation: tanh halves the gain and ReLU nearly removes it, probably because an unbounded ReLU unit with a learning rate of 0.2 is unstable under online training. We did not tune the learning rate for these two activations.

\subsubsection{Network Size and Depth}
The hidden layer of 8 neurons was never tuned. Table~\ref{tab:size} varies the width, with storage (as a multiple of the 523,355-bit baseline) counted as in Section~\ref{sec:storage}.

\begin{table}[t]
\caption{Number of Hidden Neurons on 30 Training Traces (Change in Mean MPKI Versus TAGE-SC-L, \%)}
\label{tab:size}
\centering
\scriptsize
\setlength{\tabcolsep}{2.5pt}
\begin{tabular}{rrrrrrrr}
\toprule
Hidden & Storage ($\times$base) & Sh. mob & Lg. mob & Sh. srv & Lg. srv & All & W/L \\
\midrule
2 & 5.8 & $-0.0$ & $0.0$ & $-6.5$ & $-7.4$ & $-1.88$ & 12/9 \\
4 & 8.2 & $-0.1$ & $-0.3$ & $-8.8$ & $-8.8$ & $-2.68$ & 12/10 \\
8 & 12.9 & $-0.4$ & $-0.3$ & $-10.9$ & $-10.0$ & $-3.32$ & 12/11 \\
16 & 22.4 & $-0.7$ & $-1.0$ & $-13.1$ & $-11.2$ & $-4.36$ & 19/3 \\
32 & 41.5 & $-0.8$ & $-1.2$ & $-13.9$ & $-12.1$ & $\mathbf{-4.71}$ & 16/3 \\
\bottomrule
\end{tabular}
\end{table}

Eight neurons is not the best choice for accuracy. The gain rises steadily with width, from $-1.88\%$ at 2 neurons to $-4.71\%$ at 32, and has not saturated, but storage grows almost linearly with width, and 32 neurons need 41.5 times the baseline's storage for 1.4 points more than eight. No width changes the conclusion of Section~\ref{sec:iso}, where a TAGE-SC-L with 13.9 times the storage lowers held-out MPKI by 9.6\%. We also tested depth in the earlier training-trace study: adding a second hidden layer (8+8 neurons) gave $-2.66\%$ against $-3.31\%$ for one layer, and 16+8 neurons gave $-3.43\%$, which is within noise, on all 32 training traces. Depth does not help here, but width does.

\subsubsection{One MLP per PC, Shared, or Hashed}
The final design keeps a separate MLP for each static branch, so storage grows with the number of branches. We tested a smaller number of MLPs selected by a hash of the PC; the single shared MLPs also take 12 bits of a PC hash as extra $\pm1$ inputs. Table~\ref{tab:shared} shows the results on all 32 training traces, with storage counted as before (a bank of 512 MLPs costs the same as the per-PC design with 512 PCs).

\begin{table}[t]
\caption{Shared and Hashed MLPs on 32 Training Traces (Change in Mean MPKI Versus TAGE-SC-L, \%)}
\label{tab:shared}
\centering
\scriptsize
\setlength{\tabcolsep}{2.5pt}
\begin{tabular}{lrrrrrr}
\toprule
Design & Storage & Sh. srv & Lg. srv & Mob. & All & W/L \\
\midrule
One MLP per PC & --- & $-10.6$ & $-7.4$ & $-0.3$ & $-3.31$ & 14/11 \\
4096 hashed MLPs & 96.0$\times$ & $-9.7$ & $-6.5$ & $-0.4$ & $-3.14$ & 17/5 \\
512 hashed MLPs & 12.9$\times$ & $-6.9$ & $-5.3$ & $-0.5$ & $-2.41$ & 16/10 \\
64 hashed MLPs & 2.5$\times$ & $-1.3$ & $-3.2$ & $-0.5$ & $-0.80$ & 14/9 \\
1 shared MLP, 8 hidden & 1.07$\times$ & $-0.4$ & $-2.8$ & $0.0$ & $-0.25$ & 9/13 \\
1 shared MLP, 32 hidden & 1.13$\times$ & $-0.6$ & $-2.7$ & $-0.6$ & $-0.70$ & 12/8 \\
\bottomrule
\end{tabular}
\end{table}

A single shared MLP does not work: with 8 hidden neurons it keeps under 8\% of the per-PC gain and loses on more traces than it wins, and quadrupling the hidden layer recovers only a little. The gain therefore comes from weights specific to a branch or small group of branches, as the concentration measurement in Section~\ref{sec:storage} also showed. Hashing works better than sharing: 512 hashed MLPs keep 73\% of the unbounded design's gain (4096 keep 95\%), but they need the same 12.9 times the baseline's storage, and the 4096-MLP design needs 96 times. A 64-MLP table costs only 2.5 times the baseline but keeps a quarter of the gain, mainly on long server traces. This replaces the earlier assumption that 512 per-PC MLPs would behave like an unbounded table. Even the 512-MLP design gains less on the training traces (2.41\%) than a TAGE-SC-L with 7.0 times the storage does on the held-out traces (8.10\%, Section~\ref{sec:iso}), so none of these designs changes the equal-storage conclusion.

We also ran the bounded design on the 98 held-out traces. This is a complete simulation of 512 MLPs selected by a hash of the PC, with Xavier initialization and all other settings unchanged, and not an estimate from branch-level contributions. It lowers mean MPKI by 0.84\%, against 1.03\% for the unbounded per-PC table with the same initialization, so it keeps 82\% of that gain (long server $-4.11\%$ against $-6.26\%$, short server $-0.67\%$ against $-1.06\%$, long mobile $-0.88\%$ against $-1.12\%$, short mobile $-0.81\%$ against $-0.71\%$), with 59 wins and 16 losses against 61 and 14. The headline accuracy of the paper (0.89\%) comes from the unbounded table, whereas the storage figure of 12.9 times describes a table of 512 MLPs, so the bounded result above is the accuracy that corresponds to that storage figure.

\subsubsection{Linear Model Versus MLP}
To test whether the hidden layer matters, we replaced the MLP by a logistic regression on the same 150 inputs, with the same scope, gate, cross-entropy loss and online training (script \texttt{scripts/stats\_linear.py}). Its learning rate was tuned on the 32 training traces only: 0.2, 0.05, 0.02, 0.01 and 0.005 gave $-2.72\%$, $-3.17\%$, $-3.26\%$, $-2.94\%$ and $-2.02\%$, against $-3.31\%$ for the MLP, so we used 0.02. On the training traces the linear model is almost as good as the MLP. On the 98 held-out traces (Table~\ref{tab:linear}) it is not. It lowers mean MPKI by 0.49\% (95\% confidence interval $-0.90\%$ to $-0.15\%$) against 0.89\% for the MLP, and the MLP is better on 56 traces and worse on 17 (paired Wilcoxon $p=3\times10^{-5}$; the difference of 0.40 points has an interval of 0.14 to 0.78). The MLP is ahead in every class, though not significantly on the five long server traces. The linear model's median per-trace change is zero (40 wins, 36 losses), so its gain comes mostly from long server traces. By the accounting of Section~\ref{sec:storage} it needs 3,608 bits per PC instead of 12,136, or 4.6 times the baseline's storage in total against 12.9 times. It thus keeps 55\% of the MLP's gain for 30\% of the extra storage, which is about twice as much gain per bit, but still far less than enlarging the tables gives ($-8.10\%$ for 6.0 times extra storage). The hidden layer therefore adds a real but modest part of the gain (about 45\%), and the history inputs supply the rest. A TAGE-SC-L with 3.6 times the baseline's storage lowers mean MPKI by 6.1\% on the same traces (Table~\ref{tab:curve}).

\begin{table}[t]
\caption{Linear Model Versus MLP on 98 Held-Out Traces (Change in Mean MPKI Versus TAGE-SC-L, \%)}
\label{tab:linear}
\centering
\scriptsize
\setlength{\tabcolsep}{2.5pt}
\begin{tabular}{lrrrrrrr}
\toprule
Model & Storage & Lg. srv & Sh. srv & Lg. mob & Sh. mob & All & W/L \\
\midrule
Linear, lr 0.02 & $4.6\times$ & $-4.65$ & $-0.49$ & $-0.53$ & $-0.26$ & $-0.49$ & 40/36 \\
MLP, 8 hidden & $12.9\times$ & $-5.16$ & $-0.91$ & $-0.98$ & $-0.62$ & $-0.89$ & 58/18 \\
\bottomrule
\end{tabular}
\end{table}

\subsection{Equal-Storage Comparison}
\label{sec:iso}
The designs above are not compared at equal cost: the final design needs about 12.9 times the baseline's storage (Section~\ref{sec:storage}). To test whether that storage is well spent, we gave TAGE-SC-L a similar budget by enlarging its tagged tables. Table sizes are powers of two, so the match is approximate, and we report the storage of each configuration. The baseline has 1K-entry banks (\texttt{LOGG} $=10$); setting \texttt{LOGG} to 13 and 14 gives 8K- and 16K-entry banks, which the simulator's own storage count puts at 3,677,275 bits (7.0 times the baseline) and 7,281,755 bits (13.9 times). The latter has about 8\% more storage than the MLP design (6,761,563 bits). Only the table size changes, and nothing was retuned for the larger tables. The same 98 held-out traces were used.

\begin{table}[t]
\caption{Equal-Storage Comparison on 98 Held-Out Traces (Change in Mean MPKI Versus the 65.4\,KB TAGE-SC-L)}
\label{tab:iso}
\centering
\footnotesize
\setlength{\tabcolsep}{3pt}
\begin{tabular}{lrccc}
\toprule
Class & $n$ & MLP-TAGE & TAGE-SC-L $\times$7.0 & TAGE-SC-L $\times$13.9 \\
\midrule
Long server & 5 & $-5.16\%$ & $-34.35\%$ & $\mathbf{-43.06\%}$ \\
Short server & 29 & $-0.91\%$ & $-5.44\%$ & $\mathbf{-6.96\%}$ \\
Long mobile & 14 & $-0.98\%$ & $-10.13\%$ & $\mathbf{-13.70\%}$ \\
Short mobile & 50 & $-0.62\%$ & $-8.77\%$ & $\mathbf{-9.48\%}$ \\
\midrule
All & 98 & $-0.89\%$ & $-8.10\%$ & $\mathbf{-9.61\%}$ \\
W/L & & 58/18 & 72/6 & 72/4 \\
\bottomrule
\end{tabular}
\end{table}

\begin{figure}[!tb]
\centering
\includegraphics[width=\columnwidth]{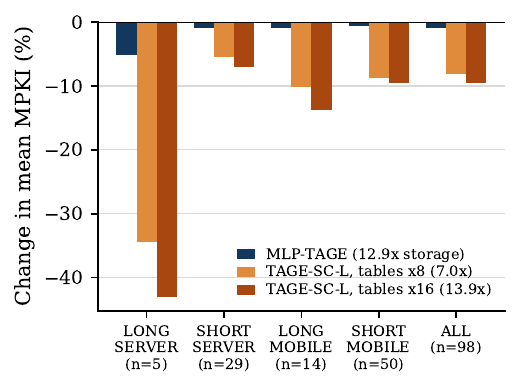}
\caption{Change in mean MPKI relative to the 65.4\,KB TAGE-SC-L by workload class on 98 held-out traces, for the final MLP-TAGE design and for TAGE-SC-L with enlarged tagged tables (negative is better).}
\label{fig:iso}
\end{figure}

Table~\ref{tab:iso} and Fig.~\ref{fig:iso} show that the enlarged TAGE-SC-L is better in every workload class. At 13.9 times the storage it lowers mean MPKI by 9.6\% against 0.89\% for the MLP design, and it improves 72 of the 78 traces whose baseline MPKI is at least 0.01, with 4 losses. The MLP design is better than it on only 6 of those 78 traces. Even the $\times$7.0 baseline, with roughly half the MLP design's storage, lowers mean MPKI by 8.1\%. The long server traces, where the MLP helped most (5.2\%), gain 43\% from larger tables. These traces contain tens of thousands of static branches, so table capacity is the likely limit on TAGE-SC-L there, whereas a per-PC MLP spends its storage on a small set of branches and some extra history bits, a far less effective use of the same bits in these experiments.

Smaller enlargements make the same point at the storage of the cheaper designs (Table~\ref{tab:curve}). A TAGE-SC-L with 2K-entry banks, which needs 1.9 times the baseline's storage, already lowers mean MPKI by 3.8\%, more than four times the MLP's 0.89\% at 12.9 times, and one with 4K-entry banks (3.6 times) lowers it by 6.1\%. At the linear model's storage of 4.6 times, linear interpolation between the 3.6- and 7.0-times configurations gives about 6.7\%, against the linear model's 0.49\%; we did not simulate that exact size. The storage of the two smaller configurations is derived from the simulator's counts for the 8K- and 16K-entry configurations by scaling the tagged tables (973,915 and 1,875,035 bits), and the per-trace results are in \texttt{data/tage\_small98.csv}. Both neural designs are therefore far below the accuracy that table capacity buys at the same or lower storage.

\begin{table}[t]
\caption{Accuracy Versus Storage on 98 Held-Out Traces (Change in Mean MPKI Versus the 64\,KB TAGE-SC-L, \%)}
\label{tab:curve}
\centering
\footnotesize
\setlength{\tabcolsep}{4pt}
\begin{tabular}{lrr}
\toprule
Predictor & Storage ($\times$base) & Change \\
\midrule
TAGE-SC-L, 2K-entry banks & 1.9 & $-3.80$ \\
TAGE-SC-L, 4K-entry banks & 3.6 & $-6.10$ \\
Linear model (150 inputs) & 4.6 & $-0.49$ \\
TAGE-SC-L, 8K-entry banks & 7.0 & $-8.10$ \\
MLP, 8 hidden (final design) & 12.9 & $-0.89$ \\
TAGE-SC-L, 16K-entry banks & 13.9 & $-9.61$ \\
\bottomrule
\end{tabular}
\end{table}

This changes how the earlier results should be read. The accuracy gains in Tables~\ref{tab:final} and~\ref{tab:why} are real, since the MLP is more accurate than TAGE-SC-L on the branches where it overrides it, but they are small compared with what the same storage buys inside TAGE-SC-L. We also ran the final MLP design on top of the TAGE-SC-L with 8 times larger tables. Mean MPKI then falls by 8.36\% against the original baseline, compared with 8.10\% for the enlarged TAGE-SC-L alone, so the MLP adds only 0.28\% (1.18\% on long server, 0.22\% to 0.41\% on the other classes), and it is better on 41 traces and worse on 29. Most of the MLP's small gain disappears once TAGE-SC-L has more capacity, while the MLP still costs about 780\,KB. We have not tested a much cheaper MLP against a TAGE-SC-L of its own size, so we cannot claim that an MLP refinement is a worthwhile addition to TAGE-SC-L.

\subsection{A Cheaper Alternative: Hashed-Weight Corrector}
\label{sec:hc}
Since the MLP's gain is spread over many branches, we also tried a corrector that shares its weights, in the style of the statistical corrector and of GEHL and perceptron predictors. It has six tables of 6-bit counters indexed by hashes of the branch address, the TAGE context (provider prediction, confidence class, and whether the statistical corrector disagrees) and the most recent 0, 8, 16, 32, 64 and 128 global history bits; two further tables indexed by the branch's last 8 and 16 outcomes were added in some runs. The sum of the selected counters is the score. It is trained on every branch with the perceptron rule (update when the sign was wrong or the magnitude was below 20), and may override TAGE-SC-L on medium- and low-confidence branches when its score exceeds a margin and the per-branch gate allows it. With 1K-entry tables the six global tables need 36,864 bits (4.5\,KB), 7\% of the 64\,KB baseline's storage and 0.6\% of the MLP design's.

These experiments used the 32 training traces only, so they are exploratory. Against the 64\,KB TAGE-SC-L the corrector did not help (change in mean MPKI, positive is worse). Without a margin it was worse: $+0.35\%$ with global tables only and $+0.50\%$ with local tables added, because an unseen context has a score near zero but still overrides TAGE. A margin of 8, 16, 32 or 48 removes the harm but gives no gain ($+0.14\%$, $+0.06\%$, $+0.02\%$, $+0.04\%$). This is plausible, since TAGE-SC-L already contains a statistical corrector of the same kind.

Zouzias et al.~\cite{zouzias2022} report gains with a small unit next to an 8\,KB TAGE-SC-L, so we repeated the test on a scaled-down TAGE-SC-L. The kit contains only the 64\,KB configuration, so we shrank every table by a factor of 8, giving 75,131 bits (9.2\,KB) and a mean MPKI of 3.05 on the training traces (1.21 for the 64\,KB baseline). This is not the official 8\,KB submission and is probably weaker. As an equal-storage reference we doubled the tagged tables (131,451 bits, $+75\%$).

\begin{table}[t]
\caption{Hashed-Weight Corrector on a 9.2\,KB TAGE-SC-L, 32 Training Traces (Change in Mean MPKI Versus the 9.2\,KB Baseline)}
\label{tab:hcsmall}
\centering
\footnotesize
\setlength{\tabcolsep}{3pt}
\begin{tabular}{lrrr}
\toprule
Configuration & Extra storage & Change & W/L \\
\midrule
Tagged tables doubled & $+75\%$ & $\mathbf{-23.34\%}$ & 27/0 \\
Corrector, 1K entries, margin 16 & $+49\%$ & $-1.15\%$ & 17/5 \\
Corrector, 1K entries, margin 32 & $+49\%$ & $-0.22\%$ & 16/7 \\
Corrector, 512 entries, margin 16 & $+25\%$ & $-0.46\%$ & 18/5 \\
Corrector, 512 entries, margin 32 & $+25\%$ & $-0.15\%$ & 11/12 \\
\bottomrule
\end{tabular}
\end{table}

Table~\ref{tab:hcsmall} shows that on the small baseline the corrector helps only slightly: at best $-1.15\%$ for $49\%$ extra storage, with 17 wins and 5 losses. Doubling the tagged tables, for $75\%$ extra storage, lowers mean MPKI by $23.3\%$ with no losses, and a crude linear interpolation to $49\%$ gives about $15\%$. The conclusion of Section~\ref{sec:iso} therefore holds at a small budget too. These runs were not repeated on held-out traces, because the gap is too large for that to change the result.

\subsection{Limitations}
Several limitations qualify these results. First, the overall gain is small (0.89\% of mean MPKI), and the long server result rests on only five traces. Second, the design uses far more storage than the baseline (Section~\ref{sec:storage}), and at equal storage an enlarged TAGE-SC-L is about ten times better (Section~\ref{sec:iso}); on top of the enlarged TAGE-SC-L the MLP adds only 0.28\%. Third, the design was chosen on 32 training traces and the held-out gain is much smaller than the training gain (0.89\% against 3.3\%), so the held-out numbers should be preferred. Fourth, most simulations use an unbounded table of per-PC MLPs, whereas the storage estimate assumes 512. A bounded table of 512 hashed MLPs keeps about four fifths of the held-out gain (0.84\% against 1.03\% for the same network, Section~\ref{sec:abl}), and a single shared MLP keeps almost none. Fifth, the simulator models neither inference latency nor pipeline timing, so the results measure accuracy only and say nothing about IPC. Sixth, the accuracy analysis (Table~\ref{tab:why}) covers only 13 traces. Seventh, the hashed-corrector and small-baseline results (Section~\ref{sec:hc}) are from training traces only, and the 9.2\,KB baseline is our own scaling of the 64\,KB design. Eighth, we did not test feeding the MLP score into the statistical corrector sum. Ninth, the design-choice studies (Section~\ref{sec:abl}) used training traces only, and the initialization, width and activation tests leave out the two largest of them, so they indicate directions and not held-out gains. They show that the final design is not tuned: eight hidden neurons is not the best width, and Xavier initialization is slightly better than our range. The linear-model comparison tuned only the learning rate, and used the same gate and inputs as the MLP. A second hidden layer (8+8 and 16+8 neurons) did not improve on one layer ($-2.7\%$ and $-3.4\%$, against $-3.3\%$).

\subsection{Predictor Storage Budget}
\label{sec:storage}

\subsubsection{TAGE-SC-L Storage Budget}
Table~\ref{tab:tagebudget} summarizes the storage budget of the baseline predictor. The TAGE component has an 8-Kbit prediction and 2-Kbit hysteresis base predictor, two bank-interleaved tagged tables (ten 12-bit and twenty 16-bit 1K-entry banks), a 3000-bit global history and a 27-bit path history. The loop predictor needs 1248 bits. The statistical corrector uses 6-bit counter tables of 128 to 1K entries, threshold and multiplier counters, and local, global and IMLI histories.

\begin{table}[t]
\caption{Storage Budget of the TAGE-SC-L Baseline}
\label{tab:tagebudget}
\centering
\begin{tabular}{lr}
\toprule
Component & Storage (bits) \\
\midrule
TAGE & 463,917 \\
Loop predictor & 1,248 \\
Statistical corrector & 58,190 \\
\midrule
Total & 523,355 (65.4\,KB) \\
\bottomrule
\end{tabular}
\end{table}

\subsubsection{MLP Storage Budget}
The MLP component has one hidden layer with 8 neurons and one output neuron, with a separate MLP for each of 512 PCs. Input storage is counted for every PC at 16 bits per input, and weights and biases at 8 bits. Table~\ref{tab:mlpstorage} gives the storage of one MLP. The final design has 150 inputs (the six features, 128 global history bits, and 16 local history bits), for 12,136 bits per MLP. This is conservative, since the history inputs are single bits and the global history is shared by all PCs.

\begin{table}[t]
\caption{Storage Requirement of One MLP: Third Implementation (22 Inputs) and Final Design (150 Inputs)}
\label{tab:mlpstorage}
\centering
\begin{tabular}{lrr}
\toprule
Component & 22 inputs & 150 inputs \\
\midrule
Input layer ($\times 16$ bits) & 352 & 2,400 \\
Hidden-layer weights ($8 \times n \times 8$ bits) & 1,408 & 9,600 \\
Output-layer weights ($8 \times 8$ bits) & 64 & 64 \\
Biases ($9 \times 8$ bits) & 72 & 72 \\
\midrule
Total per MLP & 1,896 & 12,136 \\
\bottomrule
\end{tabular}
\end{table}

Since each of the 512 PCs has its own MLP instance, the storage of the third implementation is
\begin{equation}
S_{\mathrm{MLP}} = 1{,}896\ \text{bits} \times 512 = 970{,}752\ \text{bits} \approx 121\,\text{KB},
\end{equation}
and that of the final design is $12{,}136 \times 512 = 6{,}213{,}632$ bits, about 777\,KB. The final design also keeps a 16-bit local history per PC (8,192 bits) and the gate, which adds 4096 four-bit counters (16,384 bits, about 2\,KB). The MLP, local histories and gate thus require 6,238,208 bits (about 780\,KB), and the complete predictor requires 6,761,563 bits (about 845\,KB), roughly 12.9 times the 65.4\,KB budget of the TAGE-SC-L baseline. For the third implementation the corresponding figures are 1,510,491 bits (about 189\,KB) and 2.9 times. The final design is therefore not a competitor to TAGE-SC-L at equal cost: Section~\ref{sec:iso} shows that a TAGE-SC-L with the same total storage lowers mean MPKI about ten times as much.

The 512-entry assumption is also optimistic. In the simulations every static branch gets its own MLP, so we measured how much of the gain a bounded table could keep, by ranking branches by their TAGE-SC-L mispredictions and counting the MPKI saved by the MLP's overrides on them. On the held-out trace LONG\_SERVER-1 (14,935 static branches), the 64 branches with most mispredictions account for 46\% of the mispredictions but only 22\% of the MLP's gain, and the top 512 account for 86\% and 59\%. On LONG\_SERVER-2 (89,858 static branches) the top 512 account for 36\% of the mispredictions and 15\% of the gain. The gain is thus spread over many branches, and a 512-entry table would keep only part of it. Section~\ref{sec:abl} measures this directly with 512 hashed MLPs: they keep about 73\% of the per-PC design's gain on the training traces, and 82\% on the held-out traces (0.84\% against 1.03\% with Xavier initialization). On the short and mobile traces the mispredictions are concentrated on few branches, but the MLP's net gain there is close to zero, so the same ratio is not informative.

\section{Future Directions}
Several directions could improve the practicality of the MLP-TAGE Hybrid.

First, the storage cost must come down. One shared MLP keeps almost none of the gain, and 512 hashed MLPs keep about four fifths of it but still cost 12.9 times the baseline's storage (Section~\ref{sec:abl}). Untested options are sharing only the history-input weights while keeping small per-branch output weights, quantizing the weights to a few bits, and a bounded, tagged table of per-PC weights. Any cheaper design must be compared with a TAGE-SC-L of equal total storage (Section~\ref{sec:iso}), where enlarging the tables gives 8\% to 10\%, and with the official 8\,KB TAGE-SC-L, which our kit does not contain.

Second, the network itself is not tuned. The gain rose with hidden size up to 32 neurons, and Xavier initialization was slightly better than our range, so a joint search of width, initialization and learning rate under a fixed storage budget may find a better point. A cycle-accurate IPC evaluation, with the latency of inference and online training modelled, is also needed to show whether an MPKI reduction of this size matters for performance.

Third, the inputs deserve more work than the override rule, since stronger gates did not help (Section~\ref{sec:hist}). We did not test more than 128 global history bits, path history, or folded history.

Fourth, other ways to use the learned score include feeding it into the statistical corrector sum, offline-trained models for the most frequently mispredicted branches, and adaptive or per-branch learning rates. Finally, a larger long server sample is needed, since the five traces here are consistent but too few to size the gain with confidence.

\section{Conclusion}
This paper studied whether a multilayer perceptron can refine the predictions of TAGE-SC-L, and whether the refinement is worth its storage. The first two implementations did not improve on TAGE-SC-L. The third fixed the weight initialization, widened the set of branches the MLP can influence, gated overrides with a per-branch counter, and used a cross-entropy loss. Extending the inputs to a 128-bit global history and a 16-bit local history then raised the MLP's accuracy on all four workload classes. On 98 held-out CBP-5 traces the final design lowers mean MPKI by 0.89\% (5.2\% on long server traces, 0.6\% to 1.0\% on the other classes), with 58 wins and 18 losses. Most of the gain comes from low-confidence branches. The design-choice studies on training traces show that the design is not tuned: wider hidden layers and Xavier initialization help, while one MLP shared by all branches keeps almost none of the gain and 512 hashed MLPs keep about four fifths of it. A linear model on the same 150 inputs keeps 55\% of the held-out gain (0.49\% against 0.89\%) at 4.6 instead of 12.9 times the baseline's storage, so the hidden layer contributes a real but modest part of the improvement.

These gains require roughly 12.9 times the baseline's storage by our accounting. A TAGE-SC-L with enlarged tagged tables and the same total storage lowers mean MPKI by 9.6\% (8.1\% at 7.0 times the baseline), about ten times the MLP's gain, and is better on 72 of 98 traces. The MLP adds only 0.28\% on top of the enlarged TAGE-SC-L, and a cheaper hashed-weight corrector did not improve the 64\,KB baseline. We therefore report this work as a negative result: the MLP refinement is not a better use of hardware budget than a larger TAGE-SC-L, and a learned refinement should be judged against an equally large TAGE-SC-L. What the study does show is where a learned refinement can act and why it helps long server traces most, and that its inputs, particularly history length, matter more than its override rule. Offline-trained per-program models~\cite{zouzias2022} and integration of a learned score into the existing statistical corrector remain untested alternatives.

\end{document}